\pdfoutput=1
\PassOptionsToPackage{table}{xcolor}

\documentclass[runningheads]{llncs}

\usepackage[T1]{fontenc}
\usepackage[utf8]{inputenc}

\usepackage{microtype}
\usepackage[table]{xcolor}
\usepackage{array}
\usepackage{amssymb}
\usepackage{booktabs}
\usepackage{caption}
\usepackage{float}
\usepackage{multirow}
\usepackage{graphicx}
\usepackage{enumitem}
\usepackage{amsmath,amssymb}
\usepackage{siunitx}
\usepackage{subcaption}

\usepackage[numbers,sort&compress]{natbib}

\usepackage{hyperref}

 \title{Do RAG pipelines benefit from query-biased snippets?\thanks{Accepted at ECIR 2027.}}

\titlerunning{Do RAG pipelines benefit from query-biased snippets?}

\author{
	Jonathan J Ross\inst{1} \and
	Bevan Koopman\inst{2,1} \and
	Guido Zuccon\inst{1}
}

\authorrunning{J. J. Ross et al.}

\institute{
	The University of Queensland, Brisbane, Australia\\
	\email{\{jonathan.ross,g.zuccon\}@uq.edu.au}
	\and
	CSIRO, Brisbane, Australia\\
	\email{bevan.koopman@csiro.au}
}

\begin{document}
	\maketitle

\begin{abstract}
Retrieval-augmented generation (RAG) inherits design choices shaped by decades of research into how humans search and consume results. Query-biased snippets are one such design choice: short extractive or abstractive surrogates that let a reader judge relevance without opening the full document. It is unclear whether this benefit transfers to the generator, a large language model (LLM), which can read the full document and yet, in standard RAG, cannot read beyond the snippet. On KILT-NQ and KILT-TriviaQA with three generator LLMs, we replace the top-5 retrieved Wikipedia pages with extractive (BM25, cross-encoder) and abstractive (LLM-generated) query-biased snippets, and compare answer accuracy and query-time latency against the original documents and against query-independent representations that can be pre-computed.  No snippet method consistently improves answer accuracy over the original documents: extractive snippets cut query-time latency by over 75\% but at substantially lower accuracy, while abstractive snippets match their accuracy, but producing the snippet at query time adds considerably more latency than it saves. Smaller snippet LLMs are faster only at a further loss of accuracy. Pre-computed query-independent representations such as LLM-generated summaries, by contrast, retain most of the original documents' accuracy at about a third of their latency. These findings suggest that, in standard RAG, query-biased snippets are an artefact of human-facing retrieval that the generator needs only when the page must be shortened substantially, and motivate retrieval designed for LLM rather than human consumers.
\end{abstract}

\section{Introduction}
\vspace{-6pt}

Retrieval-Augmented Generation (RAG) supplements the input of a large language model (LLM) with external documents sourced by a retrieval system \cite{lewis_retrieval-augmented_2020, guu_realm_2020}. RAG has enabled strong performance on knowledge-intensive tasks \cite{izacard_atlas_2023}, improved answer attribution \cite{bohnet_attributed_2023}, and allowed models to incorporate new knowledge without retraining. 

RAG systems are typically built on retrieval components designed for human searchers, and they inherit conventions shaped by how people read search results. One such convention is the query-biased snippet, a short representation of the document tailored to the query. Reading every retrieved document is costly, and many are not relevant, so a searcher judges relevance from the snippet and opens only the documents that seem worth reading. Query-biased snippets have been shown to improve the accuracy of these judgements while almost removing the need to open the document \cite{tombros_advantages_1998}. For a human, then, the snippet is an aid to deciding what to read, and the full document remains available.

In standard RAG the generator makes no such decision: it reads whatever representation of the document it is given. The snippet was nonetheless inherited. It entered RAG in part through pipelines built over a web search engine, which pass the engine's snippets to the generator \cite{vu_freshllms_2024}. It also seemed to suit a generator, because the snippet is contextualised to the query. For a searcher, that means seeing where the query terms appear. For a generator, it means a page stripped to the text most relevant to the query. Long contexts are costly, and they carry irrelevant content that can distract the generator \cite{cuconasu_power_2024, amiraz_distracting_2025}, so a short representation tailored to the query promised a cheaper and more focused context. Query-dependent context compression is the generator's version of the query-biased snippet: a short, query-tailored surrogate for the retrieved text, extracted or written, trained for the model's answer rather than a reader's judgement \cite{xu_recomp_2024,yoon_compact_2024,chirkova_provence_2025}.

Whether the snippet delivers for the RAG generator is unclear. A shorter context is also a less complete one: a snippet can leave out the answer, and the generator, unlike the searcher, cannot open the document to recover it. The case for a short context has also weakened as generators have improved. Long-context models now read whole documents as well as or better than retrieved chunks of them \cite{li_retrieval_2024,jiang_longrag_2024}, and what remains of the cost of a long context is increasingly latency rather than accuracy \cite{jin_long-context_2025}.

Shortening a representation reduces latency and need not reduce accuracy \cite{xu_recomp_2024,jiang_longllmlingua_2024,jin_hierarchical_2025}. At the same length, a query-dependent representation is more accurate than a query-independent one \cite{jiang_longllmlingua_2024,jin_hierarchical_2025}. But a query-dependent representation must be made at query time, which adds latency. A query-independent representation can be made once, in advance \cite{sarthi_raptor_2024,pan_llmlingua-2_2024}. We therefore ask whether query-biased snippets benefit standard RAG, in answer accuracy and in query-time latency, relative to the original documents and to query-independent representations computed in advance.

To answer this, we hold retrieval fixed and vary only what the generator reads. For each question in KILT-NQ and KILT-TriviaQA, the top-5 retrieved Wikipedia pages are replaced by query-biased snippets, either extracted from the page or written by an LLM from the page and the query. We compare each against the original pages and against query-independent representations, such as section summaries, that can be pre-computed offline. For three generator LLMs we measure answer accuracy and query-time latency, including the cost of producing the snippet itself.

 We find that no snippet method consistently improves answer accuracy over the original pages. Extractive snippets cut query-time latency by over 75\%, but cost 13 to 22 accuracy points on NQ and 5 to 6 on TriviaQA. LLM-written snippets match the original pages, but producing the snippet costs more than reading the page it replaces. The query helps only when the page is pruned to under half its length. At half or more, pruning without the query is as accurate, and can be done in advance. A pre-computed summary of each section delivers what the snippet promised: most of the original pages' accuracy, at about a third of their latency, with no work at query time.
\section{Experimental Setup}
\label{sec:experimental_setup}
\vspace{-6pt}

To isolate the effect of query dependency, we fix retrieval and vary only the page representation. For each query, five pages are retrieved. Each is passed to the generator as is, or first transformed into a query-dependent or query-independent representation. The generator produces a short-form answer. Every retrieved set contains at least one gold (relevant) page. The answer is therefore always present before transformation, and any loss is due to the representation, not retrieval.

\subsection{Datasets and Retrieval}
\label{sec:datasets}

We need single-hop, short-answer questions, source texts with section-level structure, and gold page annotations, so that a known answer-bearing page can be substituted into the retrieved set. KILT-NQ and KILT-TriviaQA \cite{petroni_kilt_2021, kwiatkowski_natural_2019, joshi_triviaqa_2017} met these criteria. 

Queries were from the KILT-NQ and KILT-TriviaQA validation sets. Those lacking gold annotations, or whose gold answer set was incomplete or unsupported by any gold page, were removed: 446 of 2,837 NQ queries and 771 of 5,359 TriviaQA queries, leaving 2,391 and 4,588 respectively.

Retrieval was performed against the KILT Wikipedia corpus: its $\sim$92.3M paragraphs were encoded with BAAI/bge-small-en-v1.5 and retrieved by cosine similarity (FAISS flat, exact search). Because the unit of representation is the Wikipedia page, the top 100 retrieved paragraphs were mapped to their source pages, and the first 5 unique pages in rank order were taken as the retrieved pages. Where no gold page was present among them, one was substituted for the fifth-ranked page; this was required for 933 of the 2,391 NQ queries (39\%) and 1,238 of the 4,588 TriviaQA queries (27\%)
 
\subsection{Page Representations}
\label{sec:representations}

Each representation is one experimental condition. All are created from the same prepared page. Preparation has two steps. Tail sections unlikely to contain answers (e.g. References, See also, External links) are removed. Pages are then truncated to 10,750 tokens (Llama 3 tokenizer), so that a generator's handling of very long contexts does not confound the comparison. Truncation affects 1,005 of the 11,032 NQ pages (9.1\%) and 1,737 of the 20,413 TriviaQA pages (8.5\%).

We evaluate ten representation methods. Original is the prepared page with no transformation. The other nine transform it, and are grouped by whether they take the query as input. Four are LLM-based and are run with two transformation models. Three take a size target, the fraction of the page retained, and are run at 5, 25, 50 and 75\%.

\textit{Query-dependent representations} are made at query time. Three are extractive: Snippet-BM25 and snippet-CE score each sentence against the query, by BM25 or the cross-encoder BAAI/bge-reranker-base, and the snippet expands outward from the top-scoring sentence to 100 words, prefixed with the page title and section header; RECOMP \cite{xu_recomp_2024} drops the sentences least relevant to the query, scored by a bi-encoder trained on Natural Questions. One is abstractive: Snippet-abstractive gives the full page and the query to an LLM in a single pass and prompts for a concise, answer-oriented summary.

\textit{Query-independent representations} depend on the page alone, so they are made once and stored. Two are pruning methods: LLMLingua2 \cite{pan_llmlingua-2_2024} labels each token as preserve or discard with a trained XLM-RoBERTa model; Selective-context \cite{li_compressing_2023} prunes sentences with low self-information under a small causal language model. Three are LLM-written: Summary summarises each section independently and reassembles the summaries under the original headers; Paraphrase rewrites each paragraph in different words and reassembles the paragraphs under the original title and headers; Propositions, following Chen et al. \cite{chen_dense_2024}, decomposes each section into a bullet list of self-contained factual statements. 

The transformation models are Llama 3.3 70B Instruct and Gemma 3 27B IT, served in FP8 with vLLM \cite{kwon_efficient_2023}.

\subsection{Answer Generation and Evaluation}
\label{subsec:evaluation}

Three open-weight long-context generators were used: Llama 3.1 8B Instruct, Gemma 3 12B IT and Qwen 3.5 9B, all run at temperature 0 with a maximum output of 100 tokens. The RAG and closed-book prompts are in the code repository.

\textit{Answer accuracy.} Each generated answer was classified as correct or incorrect by both exact match and an LLM judge (Qwen 2.5 32B) compared to the gold answers.  Accuracy is the proportion of queries judged correct, per generator and representation. Comparisons against the original pages use McNemar's test on paired per-query outcomes ($n = 2{,}391$ for NQ, $4{,}588$ for TriviaQA, $p < 0.05$, uncorrected). 

\textit{Query-time latency.} Latency was measured on a sample of 100 queries for each method and dataset.  For every representation we measure the generator's time to first token (TTFT), which captures the cost of processing the input context and scales with its length. For query-dependent representations, query-time latency also includes the transformation latency, measured as the sequential cost of transforming all five pages for a query. Query-independent representations are computed offline and their transformation cost is excluded. All latencies were measured with HuggingFace transformers in bf16, not the vLLM stack that produced the representations, with Llama 70B on two H100 GPUs and the Gemma models on one. The abstractive snippet's five pages were transformed one at a time; a deployment that batches them would be faster.
\section{Results and Discussion}
\label{sec:results-discussion}
\vspace{-6pt}

\begin{figure}[t]
	\centering
	\includegraphics[width=\textwidth]{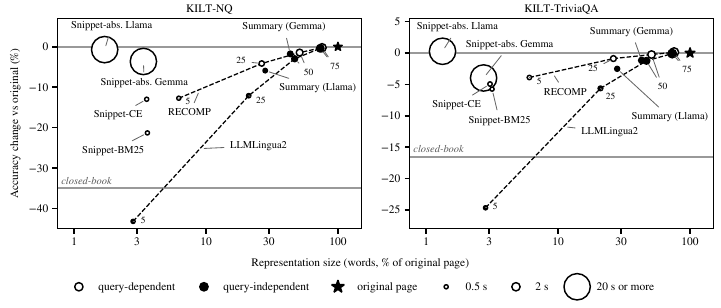}
	\caption{Accuracy change relative to the original page (percentage; mean over three generators) against representation size (mean words as a percentage of the original page, log scale). Marker area is proportional to query-time latency, capped at 20\,s: the generator's time to first token plus any query-time transformation, mean over generators, 100 query sample. Dashed lines join RECOMP (query-dependent) and LLMLingua2 (query-independent) at 5, 25, 50 and 75\% of the page.}
	\label{fig:accuracy_v_size_v_latency}
	\vspace{-6pt}
\end{figure}

\textbf{No representation reliably improves accuracy over the original pages.} Fig.~\ref{fig:accuracy_v_size_v_latency} places each of the 22 representations by mean accuracy change, size and query time. Each was tested against the original pages on each of the three generators and both datasets, 132 comparisons in all. Only two resulted in significant gains: LLMLingua2-75 on Llama 8B for NQ ($+1.9$) and the abstractive snippet (Llama) on Gemma 12B for TriviaQA ($+1.3$). Both reverse sign on the other dataset ($-0.2$ and $-2.3$).

\textbf{Extractive snippets do not benefit the generator}. Snippet-BM25 and Snippet-CE, the form built for human relevance judgements, \cite{tombros_advantages_1998} cut query time by over 75\% but are significantly worse than the original pages for every generator on both datasets, by 21 to 22 points (BM25) and 13 (CE) on NQ and by 5 to 6 and 5 on TriviaQA. A snippet built from the sentences most similar to the query shows that the page is on topic but likely omits the answer, and the generator, unlike the searcher, cannot open the page to recover it.

 \textbf{Abstractive snippets are as accurate as the original pages but far slower.} Snippet-abstractive (Llama), a form that did not exist when \citet{tombros_advantages_1998} ran their study, differs significantly from the original pages in only two of six tests: 2.3 points worse on NQ and 1.3 better on TriviaQA. On NQ it saves the generator about 2\,s of reading and spends 21\,s producing the snippet, since the snippet model reads the same pages and then writes the snippet token by token (Fig.~\ref{fig:accuracy_v_size_v_latency}). Smaller snippet models are less accurate and still far slower than reading the pages. Within the Gemma family, measured on one GPU, the 27B snippet is significantly worse than the original pages in all six tests, by 2.9 to 5.7 points, at 47\,s of query time on NQ. The 12B and 4B models cut this to 29\,s and lose 5 and 10 points, and the 1B model cuts it to 18\,s, still eight times the query time of the original pages, and loses 31 points.

\textbf{The query matters only at size targets under half the page.}
RECOMP and LLMLingua2 shorten the page to the same four budgets, with and without the query, and their lines in Fig.~\ref{fig:accuracy_v_size_v_latency} meet at 50 and 75\% and separate below. Of the two query-independent pruners, only LLMLingua2 is analysed here, because it is above Selective-context at 25, 50 and 75\%. At 5\% Selective-context is ahead for two of three generators but still 12 to 29 points below RECOMP. At 75\% RECOMP and LLMLingua2 do not differ in any of the six tests. At 50\% RECOMP wins three of six, by 0.6 to 3.0 points. At 25\% it wins all six, by 3.7 to 9.2 points, and at 5\% all six, by 9.7 to 40.6. At 75\% LLMLingua2 cuts query time by 30\% on NQ and is significantly worse than the original pages in one of six tests, by 2.6 points. Summary (Gemma), pre-computed at 43\% of the page, cuts query time by 63\% and is within 0.9 to 2.5 points of the original pages, though significantly worse in most tests. Against that summary rather than LLMLingua2, RECOMP's margin shrinks: RECOMP-25 is within 1.7 points of Summary (Llama) at 28\% of the page, and RECOMP-50 within a point of Summary (Gemma) at 43\%.

\textit{Limitations.} Retrieval is fixed at five pages. A shorter representation lets more pages fit in the context, and that benefit is not tested. The query-dependent methods are a sample, not a survey. The matched-size comparison rests on one pair of methods: RECOMP and LLMLingua2 differ in unit, sentence against token, as well as in use of the query, and RECOMP's scorer is trained on Natural Questions. We do not address browsing agents, which can open the page a snippet came from \cite{wei_browsecomp_2025}.

\section{Conclusion}
\label{sec:conclusion}
\vspace{-6pt}

We asked whether query-biased snippets benefit standard RAG. On KILT-NQ and KILT-TriviaQA with three generators, no snippet method consistently improved answer accuracy over the original pages. Extractive snippets cut query-time latency by over 75\%, but at substantially lower accuracy. Abstractive snippets match the original pages, but the snippet model reads the same pages before it writes, so producing the snippet costs more than reading the page it replaces. A pre-computed section summary, by contrast, retains most of the pages' accuracy at about a third of their latency. 
A query-biased snippet only helps when the snippet is less than half the size of the original page.

Query-biased snippets were originally designed for a human searcher who judges relevance from the snippet and opens the document when needed. The generator in standard RAG makes no such judgement and cannot open the document. Retrieval for a generator should therefore supply the page, or a representation of it computed in advance, and reserve query-time shortening for when the page must be cut substantially. Whether a snippet helps a generator that can request the full page, as a searcher opens a result, is a question for agentic RAG and future work.
	
	\bibliographystyle{splncs04nat}
	\bibliography{bibliography/references}
	
\end{document}